\documentclass[aps,prl,twocolumn,superscriptaddress,longbibliography,floatfix]{revtex4-2}

\usepackage{amsmath,amssymb}
\usepackage{graphicx}
\usepackage{booktabs}
\usepackage{color}
\usepackage[normalem]{ulem}

\newcommand{\Erad}{E_{\mathrm{rad}}}
\newcommand{\dt}{\Delta t}
\newcommand{\tauQ}{\tau_{Q}}
\newcommand{\etahi}{\eta_{\mathrm{hi}}}
\newcommand{\etalo}{\eta_{\mathrm{lo}}}
\newcommand{\aeff}{a_{\mathrm{eff}}}

\newcommand{\ind}{\mathbf{1}}

\begin{document}

\title{A Crustal-Avalanche Mechanism for Repeating Fast Radio Bursts Lacking Earthquake-Like Productivity}

\author{Yoshiyuki Inoue}
\affiliation{College of Systems Engineering and Science, Shibaura Institute of Technology, 307 Fukasaku, Minuma, Saitama 337-8570, Japan}

\author{Shotaro Yamasaki}
\affiliation{Department of Physics, National Chung Hsing University, Taichung 40227, Taiwan}

\author{Takahiro Hatano}
\affiliation{Department of Earth and Space Science, Graduate School of Science, Osaka University, Toyonaka,
Osaka 560-0043, Japan}

\date{\today}

\begin{abstract}
Repeating fast radio bursts show aftershock-like timing, but whether larger bursts trigger more successors, as larger earthquakes do, is poorly constrained. Using 17,025 burst entries from four sources observed with FAST, we count successors beyond the sub-second scale of single bursts and find no energy dependence, with a productivity exponent $\aeff=-0.030\pm0.030$. Earthquake-like sequences, forward modeled through a stochastic conversion of quake energy to radio energy and a detection threshold, lie $3.8\sigma$--$4.8\sigma$ above this value, and stay above it over a wide family of conversions. A dissipative crustal avalanche of the Olami--Feder--Christensen class, seen through the same conversion and threshold with parameters fixed without timing data, predicts both $\aeff=-0.027\pm0.035$ and the weak clustering of the bursts.
\end{abstract}

\maketitle

\emph{Introduction.}---%
Fast radio bursts (FRBs) are millisecond radio transients of extragalactic origin 
\cite{PetroffReview,ZhangReview}. 
Magnetars, strongly magnetized neutron stars (NSs), are the leading candidate engines, since the Galactic magnetar SGR 1935+2154 emitted an FRB-like burst \cite{CHIME2020,Bochenek2020,Mereghetti2020}. A few hyper-active repeaters have yielded $10^{3}$--$10^{4}$ bursts in single campaigns with the Five-hundred-meter Aperture Spherical radio Telescope (FAST) \cite{Li2021,Xu2022,Zhang2022,Zhang2023,Zhang2025}. Such samples turn individual sources into laboratories of statistical physics, in which energy and waiting-time statistics constrain the dynamics of the engine.

Two properties of a burst sequence must be distinguished. \emph{Clustering} means that events occur non-uniformly in time, while \emph{productivity} means that larger events produce more subsequent events. The waiting times are bimodal \cite{Li2021,Xu2022,Zhang2022,Konijn2024} with Omori-type correlations at short lags \cite{TotaniTsuzuki2023}, a resemblance to aftershocks that has long motivated starquake interpretations \cite{Ruderman1969,ThompsonDuncan1995,Cheng1996,Gogus1999,Melatos2008,Aschwanden2016,ZhangReview}. Productivity, however, may separate FRBs from earthquakes. In the epidemic-type aftershock sequence (ETAS) model, $N_{\rm after} \propto E_m^{a}$ with $E_m$ the mainshock energy and $a > 0$ for earthquakes, whereas repeater bursts show no clustering in energy space \cite{Zhang2024}, energy and time statistics appear decoupled \cite{TotaniTsuzuki2023,Zhang2024}, and ETAS fits return $a$ consistent with zero with uncertainties of order unity \cite{Luo2025}. However, ETAS is a phenomenological model and does not explain why.

A dissipative crustal avalanche gives a physical reason. The Olami--Feder--Christensen (OFC) automaton \cite{Olami1992}, the minimal nonconservative model of a driven brittle crust \cite{Kawamura2012}, produces short-lag clustering \cite{Hergarten2002,TanakaHatano2017}, yet the number of events that follow any given event within a short window barely depends on its size. 
Size-dependent productivity does appear in the same model when only the smaller followers of the locally largest events are counted \cite{Helmstetter2004}. Appendix~A shows that the two results come from the same simulation and differ only in how successors are counted.
The OFC automaton has been applied to pulsar glitches \cite{MorleySchmidt1996} and solar flares \cite{Hamon2002}, and other automata to NS crusts and magnetospheres \cite{Warszawski2008,Nakazato2014,KerinMelatos2022,Lander2023,Keskin2025,WangWuDai2023}, but none has been tested against the energy dependence of successor counts.

\begin{figure}[t!]
\includegraphics[width=\columnwidth]{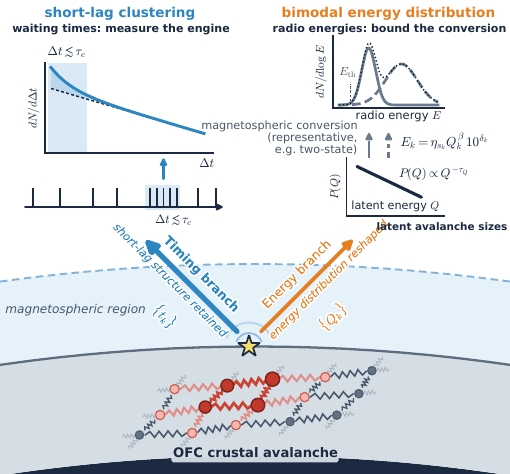}
\caption{
Two-layer model. A nonconservative crustal avalanche of the OFC class (toppling zones in dark red, stress-affected neighbors in pink) generates a latent sequence $\{t_k, Q_k\}$. On the timing branch (left) the observed waiting times retain its short-lag clustering, shown as the excess at $\Delta t \lesssim \tau_c$ over the dashed uncorrelated baseline. On the energy branch (right) the conversion of Eqs.~\ref{eq:conversion}--\ref{eq:occupation} reshapes $P(Q) \propto Q^{-\tau_Q}$ into the two-component $dN/d\log E$ (low state solid, high state dashed, total dotted). The timing branch measures the engine, while the energy branch bounds the conversion.
\label{fig:concept}}
\end{figure}

Two obstacles stand between the observed burst sequences and the engine. First, the observed radio energy is not the quake energy. A stochastic magnetospheric conversion can scramble energy ranks and erase an intrinsic energy dependence, so the conversion must be bounded by the observed energy distributions~(Fig.~\ref{fig:concept}). Second, the observed burst sequences mix two time scales. At sub-second lags, components of single bursts and correlated aftershocks cannot be told apart \cite{YamasakiTotani2025}, whereas at longer lags the events are distinct bursts. This Letter addresses both problems and tests whether triggering among distinct bursts depends on event energy. We find no such dependence, with a precision that excludes earthquake-like productivity, as expected for a dissipative crustal avalanche.

\emph{Model.}---%
We model the system with two layers (Fig.~\ref{fig:concept}). The first is a driven dissipative crust that produces a latent quake sequence $\{t_k, Q_k\}$ with intrinsic short-lag triggering. The second is an observation layer that converts quake energy to radio energy stochastically and truncates the sample at a detection threshold. Observed bursts are not in one-to-one correspondence with quakes. Because the conversion does not displace event times and observational selection only removes faint events, the short-lag timing sequence structure is comparatively robust. In contrast, the latent energies are reshaped and the latent size ranking is partially scrambled.

\emph{Crustal layer.}---%
The stressed crust is an $L \times L$ lattice of zones with local stress $x_i$, loaded quasistatically by the internal field evolution. A zone reaching its yield threshold fails, releases $\Delta_i = x_i - x_r$, resets to the residual stress $x_r$, and transfers the fraction $1-\epsilon$ of the released stress to its nearest neighbors. Cascades of failures are avalanches. Their latent measure $Q = \sum \Delta_i$ is a proxy for the released energy. This is the OFC class \cite{Olami1992}. The dissipation parameter $\epsilon$ is the fraction of released energy that leaves the elastic field, e.g., into heat, particles, and magnetospheric waves. It is an effective parameter of the minimal automaton, not a material property of the crust.

\begin{figure}[t!]
\includegraphics[width=\columnwidth]{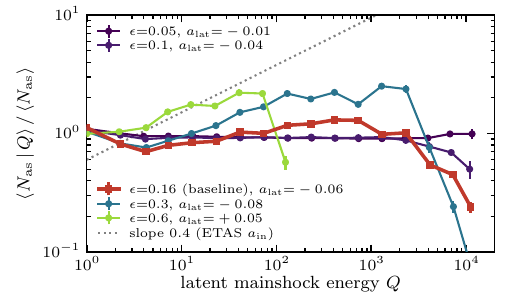}
\caption{Latent productivity of the engine. Mean number of successors within the short window after a mainshock of latent energy $Q$, normalized to the unconditional mean, for the bare $L = 128$ sequence at $\epsilon = 0.05$--$0.6$ (bins of $0.25$~dex with $\ge 100$ mainshocks, and the legend gives the fitted slope $a_{\rm lat}$). The dotted line has the slope $0.4$ of an earthquake-like input. 
\label{fig:latent}}
\end{figure}

Simulations of the OFC engine show two properties that we use below. First, the avalanche energies are distributed as a power law, $P(Q) \propto Q^{-\tauQ}$, and the index steepens with $\epsilon$. Second, the engine shows a power-law excess of short waits \cite{Hergarten2002}, but the number of events that follow an event of energy $E_m$ within a short window $\tau_c$, $N_{\mathrm{as}}(E_m) = \langle N(\dt<\tau_c \mid E_m)\rangle$, does not grow with $E_m$ over the energy range probed by the data. We write $N_{\mathrm{as}} \propto Q^{a_{\rm lat}}$ on the latent quake sequence and $N_{\mathrm{as}} \propto E_m^{\aeff}$ on burst sequences with radio energies, observed or forward modeled. We write $a_{\rm in}$ for the exponent built into an ETAS sequence, $\langle N_{\rm off} \mid E_m \rangle \propto E_m^{a_{\rm in}}$, with $N_{\rm off}$ the number of first-generation offspring of a mainshock. Figure~\ref{fig:latent} shows the second property on the latent quake sequence. The fitted slopes lie between $-0.08$ and $+0.05$ for $\epsilon = 0.05$--$0.6$. The curves rise toward the cutoff of $P(Q)$ and fall steeply above it, but the estimator applied to the data uses only the 5--95\% energy quantiles, $Q \lesssim 40$ at $\epsilon = 0.16$. When the latent sequence is split into the observing sessions of the data, the estimator gives $a_{\rm lat} = -0.02 \pm 0.05$.

The dissipation is fixed without FRB timing data. At $L = 64$ we set $\epsilon = 0.2$, which gives a latent energy index $\tau_Q \simeq 2.1$ close to the index $1.85 \pm 0.30$ of the high-energy tail of FRB~20121102A \cite{Li2021}. At $L = 128$ and $256$ we choose $\epsilon$ so that the short-lag clustering amplitude matches that of the $L = 64$ engine. For the comparison with the FRB data we adopt the patch with $L = 128$ and $\epsilon = 0.16$ as the fiducial engine. Because the estimator depends on catalog length and session structure, the prediction is evaluated on synthetic catalogs that pass through the observation layer described below and match the FAST samples in event count, session structure, and lag window. Over 300 such catalogs the engine gives $\aeff = -0.027 \pm 0.035$ (mean and realization scatter). What the engine predicts is the absence of positive productivity, not an exact exponent.

\emph{Conversion layer.}---%
Quake energy is converted to radio energy with an efficiency that depends on the magnetospheric state. As a representative model we adopt a two-state efficiency whose occupation rises with quake energy,
\begin{align}
  &\Erad{}_{,k} = \eta_{s_k}\, Q_k^{\beta}\, 10^{\xi_{k}},
  \qquad
  \xi_{k} \sim \mathcal{N}(0,\sigma_{s_k}),
  \label{eq:conversion}\\
  &P(s_k{=}\mathrm{hi} \mid Q_k)
  = \left[ 1 + (Q_b/Q_k)^{\kappa} \right]^{-1},
  \label{eq:occupation}
\end{align}
where $s_k$ is one of two states, the low- or high-efficiency state ($\etahi > \etalo$), $\eta_s$ the conversion efficiency of state $s$, $\sigma_s$ the logarithmic scatter (dex), $\beta$ the nonlinearity, $Q_b$ the transition scale between the two states, and $\kappa$ its sharpness. A detection threshold truncates the sample,
\begin{equation}
  D_k = \ind_{\{\Erad{}_{,k} > E_{\mathrm{th}}\}},
  \label{eq:gate}
\end{equation}
and the observed catalog consists of the events with $D_k = 1$. Energies are in model units, and every statistic below uses energy quantiles, so the absolute energy scale does not enter. Because $P(Q)$ has no intrinsic break, the two-component energy distribution arises from Eqs.~(1)--(2). The low state maps the abundant near-threshold quakes onto a narrow component, and the $Q$-dependent high-state occupation produces a broad one near $\eta_{\rm hi} Q_b^{\beta}$. The seven baseline parameters (Appendix~B) were chosen to resemble the energy distribution of FRB~20121102A alone, without timing data. The conclusions do not rest on these values. The state and the scatter are drawn independently of event times, so the conversion acts on the successor statistic mainly by scrambling energy ranks, which weakens any energy dependence. Within this model the observed energy distributions bound how much scrambling is allowed, and we test this below with a wide family of conversions.

\emph{Results.}---%
We use five published catalogs of four sources, FRB~20121102A \cite{Li2021} (1652 entries), FRB~20201124A in 2021 April--May \cite{Xu2022} (1863) and September \cite{Zhang2022} (881), FRB~20220912A \cite{Zhang2023} (1076), and FRB~20240114A \cite{Zhang2025} (11{,}553). The 17{,}025 entries are used as published. Waiting times are measured within observing sessions. We split each table into sessions at gaps longer than $1$~h and keep sessions with at least 8 entries. Mainshocks are binned by quantiles of each source's energy distribution over the 5--95\% range, so that differences in energy scale and threshold between sources do not enter.

\emph{Two time scales.}---%
Every catalog lists both distinct bursts and the sub-second components into which single bursts split \cite{Li2021,Zhang2025}. The within-session waiting times are therefore bimodal in every sample, with components peaking at $5$--$60$~ms and at $6$--$90$~s. We define the lag $\delta_{\rm src}$ that separates them as the minimum of a two-lognormal density fitted in $\log\dt$, which gives $\delta_{\rm src} = 0.3$--$0.8$~s. Entries closer than $\delta_{\rm src}$ are $10$--$28\%$ of the consecutive intervals. Ref.~\cite{YamasakiTotani2025} found that pairs closer than about $0.3$~s have correlated peak frequencies, with the later entry shifted downward. The same holds in the two catalogs that list center frequencies, FRB~20220912A and 20240114A, and both the correlation and the downward shift disappear near the trough. We thus regard the sub-second entries as a mixture of components of single bursts and correlated aftershocks, which cannot be separated one by one, as in the extended sub-burst picture of Ref.~\cite{YamasakiTotani2025}. Entries farther apart than $\delta_{\rm src}$ are distinct bursts.

We define successors as the bursts that follow a given burst, the mainshock, at lags from $\delta_{\rm src}$ to $\tau_c = 0.2\,\langle\Delta t\rangle_s$, where $\langle\Delta t\rangle_s$ is the session mean of the waits $\geq \delta_{\rm src}$. Waiting times are expressed as $x = \Delta t/\langle\Delta t\rangle_s$, which removes the slow day-to-day changes of the burst rate. The session medians of $\langle\Delta t\rangle_s$ are $19$--$230$~s across the samples, so $\delta_{\rm src}$ lies at $x \simeq 0.003$--$0.02$. The counting window thus spans one to two decades in most sessions, but only a factor of four in the densest ones, where $\delta_{\rm src}$ reaches $x \approx 0.05$.

\begin{figure}[t!]
\includegraphics[width=\columnwidth]{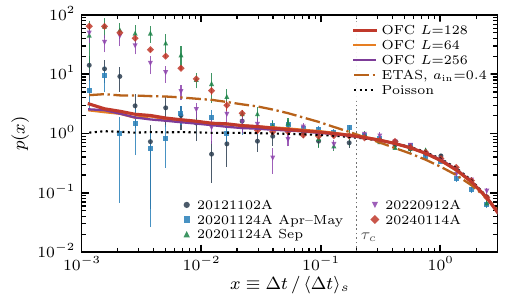}
\caption{
Waiting-time distributions. Densities $p(x)$ of all consecutive entries in the five FAST samples, normalized to the number of waits $\ge \delta_{\rm src}$, with session-bootstrap errors. Here $x = \Delta t/\langle\Delta t\rangle_s$ and $\langle\Delta t\rangle_s$ is the session mean of those waits. Entries below $\delta_{\rm src}$, at $x \lesssim 0.003$--$0.02$, are shown but excluded from all statistics. Lines show the OFC engine and an ETAS sequence with branching ratio $n = 0.4$, after the conversion and threshold and cut into catalog-matched sessions, and the Poisson expectation $e^{-x}$. The vertical line marks $\tau_c = 0.2\,\langle\Delta t\rangle_s$.
\label{fig:wtd}}
\end{figure}

\emph{Clustering.}---%
Figure~\ref{fig:wtd} shows the waiting-time distributions $p(x)$. The entries below $\delta_{\rm src}$ produce the steep rise at $x \lesssim 10^{-2}$. The model omits the internal structure of single bursts and does not reproduce this rise. Above $\delta_{\rm src}$ the bursts are close to a Poisson train. Among the waits $\ge \delta_{\rm src}$, the fraction with $x < 0.1$ is $0.074 \pm 0.004$ in the pooled samples, against $0.071$ for a Poisson train with the same sessions and cut. The OFC engine, passed through the same observation layer, predicts $0.083 \pm 0.003$, within $2\sigma$ of the data.

In ETAS, the branching ratio $n$ is the mean number of first-generation offspring per event, which equals the fraction of triggered events in a stationary sequence \cite{HelmstetterSornette2003}. An ETAS sequence with $n = 0.4$ (dash-dotted line in Fig.~\ref{fig:wtd}) gives $0.154$ for the fraction of waits with $x < 0.1$, twice the observed value. Real earthquakes show a similar excess over the bursts. Their waiting times at stationary rates follow, though only approximately \cite{Touati2009}, a gamma distribution of shape $0.67$ \cite{Corral2004}, for which the same fraction is $0.118$. Matching the data requires $n \lesssim 0.05$ (95\%) for tested Omori kernels (Appendix B) that extend beyond $\delta_{\rm src}$, whereas earthquake catalogs complete to $M \ge 3$ give $n \approx 0.6$--$0.8$ \cite{MarsanLengline2008,Nandan2017}. Aftershocks that end below $\delta_{\rm src}$ escape this bound but would appear among the sub-second entries, as a separate mode \cite{Touati2009,Touati2011}. The number of those entries limits $n$ to $\lesssim 0.2$ for every kernel tested.

\begin{figure}[t!]
\includegraphics[width=\columnwidth]{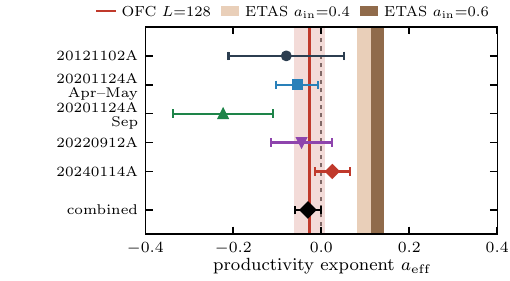}
\caption{
Productivity exponents $\aeff$ of the five FAST samples and their source-level combination (black diamond), counted at lags from $\delta_{\rm src}$ to $\tau_c = 0.2\,\langle\Delta t\rangle_s$ with calibrated block-bootstrap errors. The red line and band show the mean and realization scatter of the OFC engine over 300 catalogs matched to the samples. The light and dark bands show the $\pm 1\sigma$ scatter of ETAS mocks with  $n = 0.4$ and $a_{\rm in} = 0.4$ and $0.6$, treated identically. The dashed line marks $\aeff = 0$.
\label{fig:killtest}}
\end{figure}

\emph{Productivity.}---%
For each mainshock we count the successors $N_{\rm as}$ at lags $\delta_{\rm src} \le \dt \le \tau_c$ and fit $N_{\rm as} \propto E_m^{\aeff}$ over bins of the 5--95\% energy quantiles of each source. 
Errors are from a session block bootstrap, calibrated on engine catalogs with the same sessions (Appendix~A). The fits are shown in Fig.~\ref{fig:killtest}. Averaging the two FRB~20201124A episodes first, the four sources combine to
\begin{equation}
  \aeff = -0.030 \pm 0.030 .
  \label{eq:aeff}
\end{equation}
The OFC engine, treated identically, predicts $-0.027 \pm 0.035$. Other windows and session definitions give consistent values, and these checks are listed in Appendix~A.

ETAS mocks with $n = 0.4$, treated identically, give $\aeff = +0.098 \pm 0.016$ for $a_{\rm in} = 0.4$ and $+0.127 \pm 0.015$ for $0.6$. These fall below $a_{\rm in}$ because $N_{\rm as}$ counts all events in the window, including those unrelated to the mainshock, and the conversion scrambles energy ranks. The measurement lies $3.8\sigma$ and $4.8\sigma$ below them.

\emph{Rank scrambling.}---%
An earthquake-like engine could still hide behind a conversion that scrambles energy ranks more than the baseline, because $\aeff$ measures productivity only as far as the observed energies keep the order of the quake energies. Within the two-state conversion the energy distributions limit this, because a large scatter $\sigma_{s_k}$ would broaden their narrow low-energy component. We draw conversions over a wide range of the parameters of Eqs.~(1)--(3), with scatter up to $0.3$~dex in the low state and $0.6$~dex in the high state, and keep those whose two-component fits fall within the range of the five samples (Appendix~B). They all scramble more than the baseline, with rank correlations between $Q$ and $E_{\rm rad}$ of $\rho_{\rm S} = 0.42$--$0.86$, against $0.90$ for the baseline. Over these conversions, the smallest values from the ETAS mocks are $\aeff = +0.073$ for $a_{\rm in} = 0.4$ and $+0.122$ for $0.6$. They lie $3.1\sigma$ and $4.7\sigma$ above the measurement. The engine gives $-0.023$ to $+0.005$ over the same conversions. Because the low-energy component may be shaped in part by incompleteness \cite{Wu2025} and by band-limited energy loss \cite{Liu2026}, the limit on the scatter is uncertain. As a conservative check, we also allow scatter about 1.5 times larger, which lowers the ETAS values to $+0.047$ and $+0.078$ ($2.4\sigma$ and $3.3\sigma$).

\emph{Discussion.}---%
Earthquake-like triggering fails in both clustering and productivity. Above $\delta_{\rm src}$ the bursts are close to a Poisson train, which limits an ETAS branching ratio to $n \lesssim 0.05$--$0.2$, well below the seismic $0.6$--$0.8$ \cite{MarsanLengline2008,Nandan2017}, and the productivity exponent $\aeff = -0.030 \pm 0.030$ lies $3.8$--$4.8\sigma$ below ETAS mocks passed through the same conversion. The OFC engine, with parameters fixed without timing data, agrees with the data in both clustering and productivity. 

The two time scales limit our result to lags above $\delta_{\rm src}$. Below it the entries mix components of single bursts with correlated aftershocks and make up $22\%$ of the intervals in the pooled samples, against $5\%$ in the engine. The analysis was not blind. The floor $\delta_{\rm src}$ was adopted after these sub-second lags were found to carry a positive dependence, but its value is set by the trough of the waiting-time distribution, not by $a_{\rm eff}$. Lowering it to $10$~ms gives $+0.022 \pm 0.020$ for the four sources, still $3.3\sigma$ and $4.7\sigma$ below the ETAS mocks. The only significant positive dependence, $+0.090 \pm 0.024$ in FRB~20240114A, comes from lags below $\delta_{\rm src}$, where we make no claim about productivity. Just above it, a bright burst may hide fainter ones while its dispersed signal crosses the band ($0.5$--$1.3$~s), but counting only lags longer than the crossing time gives $\aeff = -0.062 \pm 0.041$, still $3.4\sigma$ and $4.0\sigma$ below the ETAS mocks. Correlations confined to sub-second lags agree with Refs.~\cite{TotaniTsuzuki2023,Tsuzuki2024}, which find aftershock-like correlations only below $\sim1$~s and a Poisson process above, and the steep rise of $p(x)$ below $\delta_{\rm src}$ is roughly consistent with the power law expected for Omori sequences \cite{Shcherbakov2005}, although components of single bursts may also contribute.

The data thus prefer a class of engines, weakly clustered processes without earthquake-like productivity. A dissipative crustal avalanche of the OFC class is a minimal physical realization of this class for a magnetar crust. Its flat productivity over the range probed is a property of the dynamics, whereas ETAS fits return it only as a parameter value \cite{Luo2025}. The forward-observed exponent stays nonpositive for every dissipation and patch size tested. A Poisson process with an energy-independent rate also matches both statistics above $\delta_{\rm src}$. What the avalanche adds is a physical engine, with a latent power law and a recurrence prediction. The data do not single out OFC dynamics among such engines, and the latent power law is not by itself evidence for self-organized criticality \cite{Petrelis2023}. This view resolves the apparent conflict with Ref.~\cite{FamilyFeud2026}, whose diagnostic separates FRBs from earthquake \emph{catalogs}, not from a crustal-avalanche engine seen through a stochastic conversion.

The two-state conversion is representative rather than unique, but its states could correspond to the two fates of the Alfv\'en waves launched by a quake. Waves that remain in the linear regime may dissipate within the magnetosphere \cite{Yuan2022}, potentially powering radio emission near the star \cite{KumarBosnjak2020,Lu2020}. Stronger waves can enter the nonlinear regime and drive relativistic outflows, which may radiate at larger distances from the star \cite{Yuan2020,Beloborodov2021,Yuan2022}. This is expected to become more likely for larger quakes, as the high state does in Eq.~(2). The escape and detectability of a burst may also depend on the magnetospheric geometry and the viewing direction \cite{Ioka2020,Beloborodov2024} and on propagation effects such as induced scattering \cite{Nishiura2026}, which add scatter that the stochastic conversion absorbs. The baseline requires the escaping branch to convert more efficiently, which current models do not settle. Either way the emission adds delays of milliseconds, so the timing statistics do not depend on the branch.

The framework is falsifiable. A significantly positive source-level exponent would exclude the engine class tested here, and energy distributions that require rank-destroying scatter would invalidate the two-layer picture. The engine also predicts that the brightest bursts recur near $t_{\rm asp} \simeq \epsilon\,\tau_{\rm load}$, with $\tau_{\rm load}$ the loading time of a zone \cite{KawamuraAsperity2010} (Appendix~A). Joint radio, X-ray, and rotational catalogs of a single source such as SGR~1935+2154 \cite{CHIME2020,Bochenek2020,Mereghetti2020,Hu2024} could provide stringent tests of these predictions \cite{Tsuzuki2024,Melatos2008}.

\begin{acknowledgments}
This work was supported by JST FOREST Program (Grant Number JPMJFR256L, Japan) and MEXT Supporting Pioneering Research through AI for 1,000 Discovery challenges Program (SPReAD) Japan Grant Number JPMXP1726291302. Y.I. is also supported by JSPS KAKENHI grant Nos.\ JP22K18277, JP26H00604, and JP26K22331. S.Y. acknowledges the support from the National Science and Technology Council of Taiwan (NSTC) through grant numbers 113-2112-M-005-007-MY3 and 113-2811-M-005-006-. T.H. thanks JSPS KAKENHI (No.~25K00927) and the MEXT programs Data Creation and Utilization-Type Material Research and Development Project (No.~JPMXP1122684766) and The Second Earthquake and Volcano Hazards Observation and Research Program (Earthquake and Volcano Hazard Reduction Research).
\end{acknowledgments}

\emph{Data availability.}---The data that support the findings of this article are openly available 
\cite{Li2021,Xu2022,Zhang2022,Zhang2023,Zhang2025}.

\bibliography{references}

\appendix

\section{Appendix A: The Olami--Feder--Christensen model and the productivity estimator}
\label{app:ofc}
\emph{Definition and implementation.}---%
Each site of an $L\times L$ lattice carries a stress $x_i \in [0, x_c)$ \cite{Olami1992}. All sites are loaded uniformly at rate $\mu$ until one reaches $x_c$. A site with $x_i \ge x_c$ topples, resets to $x_r$, and transfers $\alpha\,\Delta_i$ to each nearest neighbor, with $\Delta_i = x_i - x_r$ and $\alpha = (1-\epsilon)/4$, and the cascade continues until all sites are subcritical. The released stress is $Q=\sum \Delta_i$, and time is in units of $\tau_{\rm load} = (x_c - x_r)/\mu$. We use $x_c = 1$, $x_r = 0$, no loading noise, and open boundaries, which represent a finite active patch in more stable crust and prevent the synchronization of a periodic lattice \cite{Grassberger1994,MiddletonTang1995,OtaniKame2026}. On these finite patches the exponent $\tau_Q$ steepens with $\epsilon$ (Fig.~5), although it may converge to a common value at large $L$ \cite{LisePaczuski2001}, which lets the observed energy index bound $\epsilon$. The fiducial catalogs are three seeds of $3 \times 10^8$ avalanches at $L = 128$ and $\epsilon = 0.16$, with the first $10^8$ discarded as transient \cite{Lise2002}, and their $\tau_Q$, clustering amplitude, and fraction of single-site avalanches agree to $\lesssim 1\%$. Waiting times are the inter-avalanche intervals, normalized as in the data, and the curves in Fig.~\ref{fig:wtd} are engine predictions, not fits.

\begin{figure}[t!]
\includegraphics[width=\columnwidth]{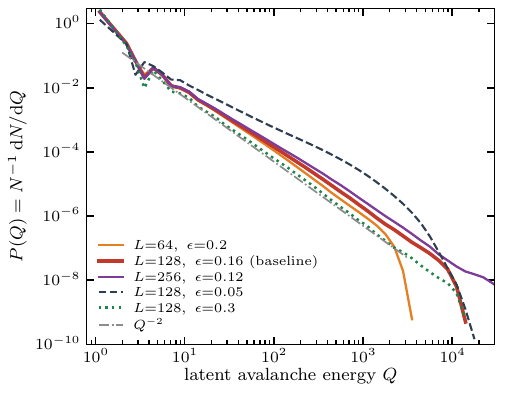}
\caption{Latent avalanche-energy distributions $P(Q)$ of the three catalog-matched patches ($\epsilon = 0.2$, $0.16$, and $0.12$ for $L = 64$, $128$, and $256$) and of the $L = 128$ patch at $\epsilon = 0.05$ and $0.3$, in bins of $0.1$~dex. The dash-dotted line has the slope $Q^{-2}$.
\label{fig:PQ}}
\end{figure}

\emph{Finite size and dissipation.}---%
The size of the active patch is not known, so we compare $L = 64$, $128$, and $256$. The short-lag clustering grows with both $\epsilon$ and $L$, and we set $\epsilon = 0.16$ and $0.12$ at $L = 128$ and $256$ so that the clustering amplitude, the fraction of latent waits shorter than $0.1$ mean waits in units of its Poisson value, matches that of the $L = 64$, $\epsilon = 0.2$ engine to within $5\%$ ($1.43$, $1.50$, and $1.43$). The dissipation is thus an effective parameter calibrated for each patch size. On catalogs matched to the five FAST samples the three patches give forward-observed $\aeff = -0.020 \pm 0.027$, $-0.027 \pm 0.035$, and $-0.026 \pm 0.032$. Their waiting-time distributions coincide (Fig.~\ref{fig:wtd}), and their latent energy distributions share $\tau_Q \simeq 2$ below a cutoff that grows with $L$ (Fig.~\ref{fig:PQ}). At $L = 128$ the forward-observed exponent stays between $-0.042$ and $-0.007$ for $\epsilon = 0.05$--$0.3$. On longer contiguous catalogs the same sequences give more negative values (down to a latent $-0.165 \pm 0.045$ at $L = 256$), because slow changes of the stress state correlate the mean energy and the mean activity of an epoch. We do not extrapolate to large $L$.

\emph{Latent productivity.}---%
The slopes in the legend of Fig.~\ref{fig:latent} are fitted over the full range, including the drop above the cutoff. Fitted below the cutoff they are positive for $\epsilon \ge 0.16$ ($+0.12$ at the baseline), because the rate rises toward the cutoff, at energies above the 95\% quantile probed by the data. The rise toward the cutoff is about a factor of two at $\epsilon = 0.16$ and two to three at $\epsilon \gtrsim 0.3$. Within the quantile range the rate is not monotonic, so direct fits depend on the range and weighting, and the main text quotes the estimator applied to session-matched latent catalogs. For $\epsilon \gtrsim 0.4$ toppling is dominated by single sites and the latent dynamic range collapses. 

\emph{Error calibration.}---%
The session block bootstrap captures the correlation of successor counts within a session but not the scatter between realizations of the avalanche engine with the same sessions. The data uncertainties are therefore multiplied, sample by sample, by the ratio of that scatter to the mean block-bootstrap error ($1.1$--$1.5$ at $\tau_c = 0.2\,\langle\dt\rangle_s$). ETAS realizations give equal or smaller ratios, so the scaling is conservative for the ETAS comparison. The two episodes of FRB~20201124A are averaged with equal weights, and the four sources are combined with inverse-variance weights from the calibrated errors. Model realizations are combined with weights from the block-bootstrap errors of the data, and model bands are their realization scatter. Significances quoted against a model divide the difference by the quadrature sum of the calibrated data error and the realization scatter of the model.

\emph{Selected mainshocks.}---%
Ref.~\cite{Helmstetter2004} finds OFC aftershock numbers growing with mainshock size when only locally largest events are taken as mainshocks and only their smaller followers as aftershocks. Both results hold in one $L = 128$ catalog. Counting all successors, as we do, gives slopes between $-0.13$ and $-0.04$ for windows of $0.1$--$10$ mean waits, whereas this restricted count on the same events gives $+0.16$ to $+0.43$. The difference lies in the statistic, not in the model, and we apply only the full successor count to the FRB catalogs.

\emph{Asperity recurrence.}---%
Large avalanches recur quasi-periodically with a period $\simeq \epsilon\,\tau_{\rm load}$ \cite{KawamuraAsperity2010}, because a region that fails as a whole returns to the same stress configuration once the dissipated fraction is reloaded. In the three engines the local recurrence time is within $4\%$ of $\epsilon\,\tau_{\rm load}$, also among the brightest events after conversion and selection. In the full train the rate of pairs among the brightest $0.1\%$--$3\%$ of events is enhanced by $60\%$--$20\%$ at this lag, which is $1.2 \times 10^{3}$ mean waiting times for the fiducial patch, and detecting the excess needs a few $10^{5}$ bursts in continuous monitoring.

\textit{Robustness of the measurement.}---The lags are $\delta_{\rm src} = 0.82$, $0.58$, $0.35$, $0.50$, and $0.32$~s for FRB~20121102A, 20201124A Apr--May, 20201124A Sep, 20220912A, and 20240114A, and the per-sample exponents are $-0.080 \pm 0.131$, $-0.055 \pm 0.047$, $-0.223 \pm 0.114$, $-0.045 \pm 0.070$, and $+0.025 \pm 0.040$. At $\tau_c = 0.1$ and $0.3\,\langle\Delta t\rangle_s$ the data give $-0.053 \pm 0.039$ and $-0.020 \pm 0.020$, and the engine $-0.031 \pm 0.044$ and $-0.025 \pm 0.031$, with the ETAS mocks at least $3.7\sigma$ above the data. Session gaps of 0.5--2~h change the result by less than its error. Energies shuffled within sessions give values consistent with the observed ones ($p \ge 0.15$) in all samples but the September episode of FRB~20201124A, which lies $2.8\sigma$ on the negative side.

\section{Appendix B: The conversion layer}
\label{app:conversion}

Each quake is assigned the high state with the probability of Eq.~(2) and a radio energy with lognormal scatter $\sigma_s$ about $\eta_s Q^\beta$, and events below $E_{\rm th}$ are discarded. Energies are in units in which the smallest quake has $Q = 1$ and $\eta_{\rm lo} = 1$. The seven baseline parameters are $\beta = 1$, $\eta_{\rm hi}/\eta_{\rm lo} = 4$, $Q_b = 1.5$, $\kappa = 4$, $\sigma_{\rm lo} = \sigma_{\rm hi} = 0.2$~dex, and $E_{\rm th} = 0.5$, which removes the faintest $\simeq 3\%$ of the engine events. In scans the threshold is instead a fixed quantile of the radio energies. A resolved two-component distribution is generic, and a valley persists over $\sim 80\%$ of the plane $0.5 \le \log_{10}(\eta_{\rm hi}/\eta_{\rm lo}) \le 2.5$, $0.1 \le \sigma \le 0.5$. The same conversion and threshold are applied to the ETAS mocks, which have branching ratio $n = 0.4$, Omori exponent $p = 1.5$, $c = 0.05$ mean background intervals ($c \simeq 0.08\,\langle\dt\rangle_s$), and power-law marks of index $1.8$ over $2.5$ decades. The inputs $a_{\rm in} = 0.4$ and $0.6$ correspond to seismic productivity $10^{\alpha M}$ with $\alpha = 0.6$ and $0.9$ for $E \propto 10^{1.5M}$, against measured $\alpha = 0.8$--$1.05$ \cite{Helmstetter2003,HelmstetterKaganJackson2005}. The Omori exponent is the low end of the range $1.5$--$2.5$ found for FRBs \cite{TotaniTsuzuki2023}. The bounds on $n$ use twelve kernels with $p = 1.5$, $2$, and $3$ and $c = 0.001$, $0.003$, $0.01$, and $0.05$ mean background intervals. The exponent $\aeff$ is not an estimator of $a_{\rm in}$. Events unrelated to the mainshock dilute the slope, and the dilution grows as the branching ratio falls. The mocks give $+0.071$ and $+0.095$ at $n = 0.2$ and $+0.043$ and $+0.057$ at $n = 0.1$.

Maximum-likelihood fits to the published energies prefer a two-lognormal mixture over a single lognormal in every sample ($\Delta{\rm AIC} \ge 53$), with low-component widths of $0.17$, $0.28$, $0.37$, $0.27$, and $0.29$~dex. For the conversion family, parameters are drawn uniformly from $\beta \in [0.5, 1.0]$, $\sigma_{\rm lo} \in [0.10, 0.30]$, $\sigma_{\rm hi} \in [0.30, 0.60]$~dex, $\eta_{\rm hi}/\eta_{\rm lo} \in [2, 8]$, $\kappa \in [2, 8]$, and a detected fraction in $[0.5, 0.9]$, with $Q_b$ log-uniform between the 30th and 95th percentiles of the latent marks. These are the ranges admitted by a likelihood fit to the energies of FRB~20121102A. A draw is accepted if the two-lognormal fit of its forward-modeled energies falls within the range spanned by the fits to the five samples, with a low-component width of $0.17$--$0.37$~dex, a component separation of $0.46$--$1.05$~dex, a low-component weight of $0.23$--$0.56$, and $\Delta{\rm AIC} > 20$. Each accepted conversion is evaluated with twelve ETAS realizations, and the five lowest are re-evaluated with 100. The realization scatter of these lowest conversions is $0.013$--$0.015$. The extended family allows $\sigma_{\rm lo} \le 0.45$ and $\sigma_{\rm hi} \le 0.85$~dex. 
The baseline is a representative conversion. It was fixed at an early stage to resemble the two-component distribution of FRB~20121102A and has not been retuned. Its two-lognormal fit gives a low-component width of $0.164$~dex and a separation of $1.06$~dex, just outside the range of the five samples, by amounts comparable to the bootstrap errors of the samples that set those edges ($0.009$ and $0.03$~dex). It scrambles ranks less than any accepted conversion, and the bounds quoted for the family do not use it.

\end{document}